\documentclass[sigconf,anonymous=false]{acmart}

\usepackage[inline]{enumitem}
\AtBeginDocument{%
  \providecommand\BibTeX{{%
    \normalfont B\kern-0.5em{\scshape i\kern-0.25em b}\kern-0.8em\TeX}}}

\setcopyright{acmcopyright}
\copyrightyear{2025}
\acmYear{2025}
\acmDOI{}

\acmConference[SIGIR '25]{The 48th International ACM SIGIR Conference on Research and Development in Information Retrieval}{July 13-18,
  2025}{Padova, Italy}
\acmPrice{15.00}
\acmISBN{978-1-4503-XXXX-X/18/06}

\begin{document}

\title{TG-CLEA: A Triplet Graph Attention Network with Contrastive Learning for Next Basket Recommendation}
\titlenote{Author manuscript.}

\author{Somayeh Zamani}
\email{somayeh.zamanikasbi@student.uni-siegen.de, zamani.master@gmail.com}
\affiliation{%
  \institution{University of Siegen}
  \city{Siegen}
  \country{Germany}
}

\author{Hamed Talebi}
\email{hamed.talebi.aut@gmail.com}
\affiliation{%
  \institution{Amirkabir University of Technology}
  \city{Tehran}
  \country{Iran}
}

\author{Mohammad Aliannejadi}
\email{m.aliannejadi@uva.nl}
\affiliation{%
  \institution{University of Amsterdam}
  \city{Amsterdam}
  \country{The Netherlands}
}

\author{Roman Obermaisser}
\email{roman.obermaisser@uni-siegen.de}
\affiliation{%
  \institution{University of Siegen}
  \city{Siegen}
  \country{Germany}
}

\begin{abstract}
Predicting a user's future purchases in next-basket recommendations, considering their historical basket sequence, recently has gained considerable attention both in academia and industry. To improve recommendations, it is crucial to filter out irrelevant baskets and identify truly relevant items, given the unpredictable nature of user behaviors. In this regard, graph-based recommender systems use neighborhood data to derive embeddings. Therefore, in this paper, we propose the novel method, TG-CLEA that utilizing the power of graph attention mechanisms with previously denoised triplet input data can enhance the ability of the next basket recommendation engine to capture intricate relationships and patterns, improving its overall performance. To achieve this, we adopt the CLEA denoising generator empowered by Gumbel Softmax. We then adaptively extract items relevant to the target item from a historical basket, obtaining two sub-basket sequences for each basket over each user. After that, we represent the positive and negative sub-baskets by creating two graphs, each based on their respective constituent items as well as the anchor graph as the inputs of the graph attention network. Finally, a two-stage anchor-guided contrastive learning process is used for relevance modeling. We conduct our experiments over three real-world datasets. The results demonstrate that our proposed TG-CLEA outperforms existing state-of-the-art alternatives in recommendation performance.
\end{abstract}



\maketitle

\section{Introduction}
A recommender system assists users in discovering the items they require within vast inventories. Different industries, including e-commerce \cite{Li2017,Qin2021}, retail \cite{Ariannezhad2022}, media \cite{Wu2023}, banking \cite{Sharaf2022}, etc., employ recommender systems to address the issue of information overload, enhancing the overall user experience. Next basket recommendation is one of the core recommendation tasks in e-commerce where a set of items that are mostly possibly purchased by users in the next shopping behavior based on their shopping records (usually a sequence of transactions) \cite{Ariannezhad2022,Li2022,He2023} is predicted. An effective recommender needs to sift through diverse and random user behaviors to find the right items for recommendation. This is because user baskets often contain irrelevant items, which can drown out the important signals. Thus, the recommender must extract the relevant items to infer accurate recommendations \cite{Wang2018}.

It is crucial to take into account the correlations present in a user's personalized sequence of actions when providing recommendations for their next basket of items. Sequential recommendation entails examining the ordered, timestamped records of previous user interactions to discern patterns and enhance the accuracy of recommendations \cite{Li2022}. Most existing solutions focus on modeling historical interactions in a sequential manner \cite{Rendle2010, Yu2016,Hu2020,Ariannezhad2022, Qin2021}.

In this paper, we propose the TG-CLEA approach that integrates graph attention mechanisms to obtain sophisticated patterns in denoised triplets of input graph data for improved recommendations. To do this, initially, a denoising generator (G) with Gumbel Softmax \cite{Qin2021} is used to separate relevant and irrelevant items into positive and negative sub-baskets, facilitating the identification of target-related items. Following item-level denoising, two sequences of sub-baskets are created. Each sub-basket's representation is then formed using a graph structure, indicating relevant preferences or irrelevant noise concerning the target item. The utilization of triple input data within graph attention mechanisms enables the dynamic exploration of various facets of items based on user preferences, coupled with the integration of a contrastive loss function to enhance overall performance. In summary, our contributions are as follows:
\begin{itemize}[nosep, leftmargin=*]
\item We utilize the graph structure to represent the positive and negative sub-basket sequences split by an item-level denoising generator as well as the anchor. This approach helps explicitly extract the items relevant to the target item and capture high-order complex dependencies more effectively.
\item We propose TG-CLEA, a novel architecture that integrates the triple input data into graph attention mechanisms for adaptively mining the different aspects of items to user preferences followed by a contrastive loss to boost overall performance.
\item We demonstrate the effectiveness of TG-CLEA in comparison with state-of-the-art models through experiments on three real-world datasets, where TG-CLEA is shown to significantly outperform the baselines in terms of Precision, Recall, F1, and NDCG.
\end{itemize}

\begin{figure}[h]
  \centering
  \includegraphics[width=\linewidth]{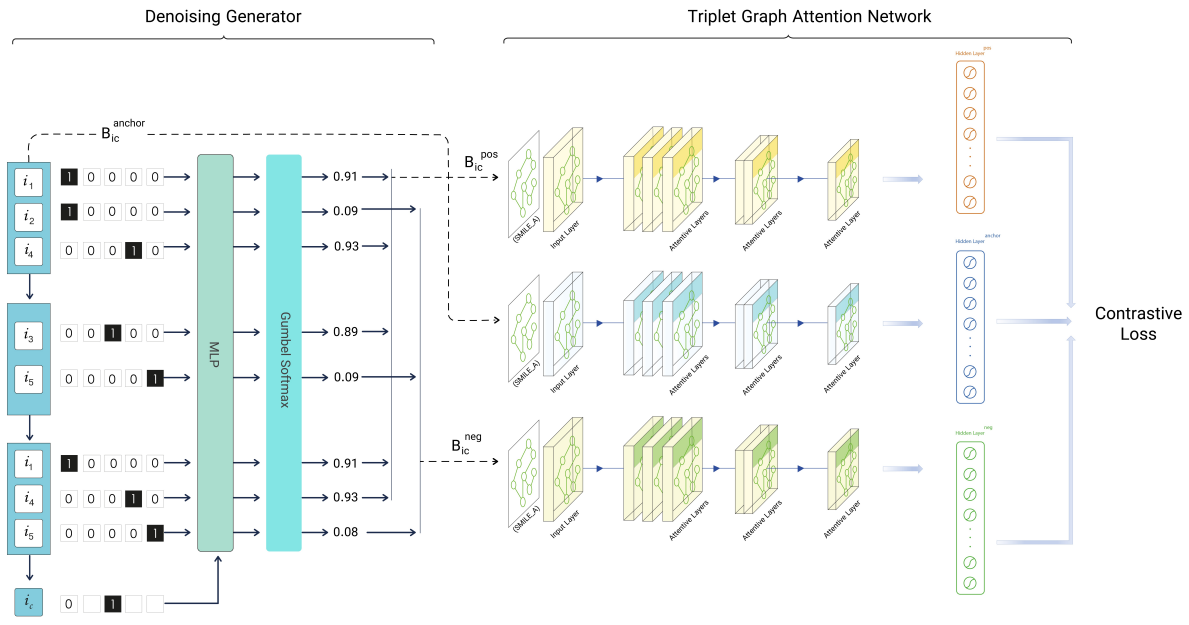}
  \caption{The architecture of the TG-CLEA}
\end{figure}

\section{Related work}
In this section, we will briefly review two closely related topics, namely next basket recommendation, and graph contrastive learning.

\textbf{Next Basket Recommendation.} Next basket recommendation is a fundamental task in e-commerce, predicting the set of items a user is likely to purchase next based on their shopping records(usually a sequence of a transaction)\cite{Ariannezhad2022,Li2022,He2023}. Considering correlations in a user's personalized sequence behavior is crucial for accurate next basket recommendations in e-commerce. This involves analyzing past user actions ordered by timestamps to identify patterns and enhance recommendation accuracy \cite{Li2022}. Early studies focus on Markov Chain (MC) methods \cite{Rendle2010,Wang2015,He2023}. However, MC-based approaches in next basket recommendation solely model transactions between adjacent baskets, which hinders exploration of user interests by failing to capture high-order long-term dependencies. With the development of deep learning, RNN-based methods such as DREAM \cite{Yu2016}, CLEA \cite{Qin2021} and Beacon \cite{Le2019} apply RNN to capture the long-term dependency in basket sequence \cite{Mai2023,Shen2022,Hu2020}. However, RNNs fail to capture the importance of repeated purchases and the frequency of personalized items \cite{Hu2019}. In this regard, the TIFU-KNN \cite{Hu2020} and ReCANet \cite{Ariannezhad2022} models consider repeated item relations and perform better than other RNN-based approaches \cite{Li2023}. While these methods are effective, they fail to exclusively consider the most relevant items, complicating preference learning and limiting performance and interpretability \cite{Qin2021}. To enhance RNN approaches, attention-base methods \cite{Li2020,Vaswani2017,Ying2018b} adaptively mine the different aspects of each item to user preferences using attention mechanism to focus on truly relevant baskets \cite{Mai2023,Shen2022,Hu2020,Che2019}.

\textbf{Graph Contrastive Learning.} Graph is a data structure that represents associations between nodes through edges which is well suited to the representation of entity associations in recommendations \cite{Su2024}. Initially, a random walk was employed by \cite{Grover2016,Perozzi2014} to extract some node sequences from a graph and encode each node within an embedding. Some fundamental works such as \cite{Kipf2016,Ying2018a,He2020,Liu2020,Wang2019} design graph convolutional neural network for learning representations of nodes in graph. \cite{Velickovic2017} introduces the attention mechanism, which assigns different nodes different weights based on their relative importance when aggregating neighbor nodes. These methods attempt to mitigate the impact of irrelevant items by assigning weights to them, but this doesn't completely eliminate noise from affecting relevant signals. To ensure clearer recommendations, it is crucial to directly remove irrelevant items. Balancing the limited labeled data with model demand necessitates maximizing information extraction from historical interactions. Contrastive learning has been widely used in some fields to alleviate sparse data issues by mining self-supervised signals from unlabeled data using contrastive pairs \cite{Su2024}. To this end, \cite{Qin2021} constructed a denoising generator to denoise the baskets using a contrastive learning model and then extracted relevant items to enhance recommendation performance. However, this method relies on GRU, which is a special form of RNN, to model the sequential dependency hidden in the sequence of user interactions. In contrast to their work, our TG-CLEA incorporates graph attention mechanisms into previously denoised triplet input graph data to capture intricate patterns.

\begin{table}
  \caption{Dataset statistics}
  \label{tab:dataset_statistics}
  \begin{tabular}{llll}
    \toprule
                            & \texttt{Instacart} & \texttt{Dunnhumby} & \texttt{Ta-Feng} \\
    \midrule
    \#users                 & 6,886 & 36,241 & 13,949 \\
    \#items                 & 8,222 & 4,995 & 11,997\\
    \#baskets               & 112,503 & 176,849 & 93,372 \\
    avg.\ basket size       & 9.20 & 10.80 & 6.27\\
    avg.\ basket per user   & 16.33 & 5.00 & 6.69 \\
    \bottomrule
  \end{tabular}
\end{table}

\section{Our approach}
In this section, we first formalize the problem of next basket recommendation. Then, we represent a description of the main modules of the proposed TG-CLEA.

\subsection{Problem Formulation}
In general, let $U=\{u_1,u_2,...,u_{|U|}\}$ denotes the user set and $I=\{i_1,i_2,...,i_{|I|}\}$ denotes the item set, where $|U|$ and $|I|$ represent the total count of distinct users and items, respectively. For every anonymous user $u\in U$ we use $B_u=\{b^1_u, b^2_u, ..., b^n_u\}$ in chronological order, to denote the recent purchase history of size $n$, where $b^t_{u,i_c}\in I$ represents $t$-th basket containing the items purchased by the user at that time. We aim at extracting the positive sub-basket sequence $B_{u,i_c}=\{b^1_{u,i_c},b^2_{u,i_c},...,b^n_{u,i_c}\}$ from $B_u$, where $b^t_{u,i_c}$ consists of only the relevant items in $b^t_u$ w.r.t. the target item $i_c$ $(i.e., b^t_{u,i_c} \subseteq b^t_u)$, and predict the likelihood that user $u$ will purchase $i_c$ at the next visit on the basis of $B_{u,i_c}$.
\subsection{TG-CLEA Architecture}
The whole architecture of TG-CLEA is illustrated in Figure 1. Given a basket $b_t$ and a target item $i_c$, our approach adopts the CLEA \cite{Qin2021} denoising generator, which automatically identifies the items contained in basket $b_t$ that are relevant to the user's preferences over item $i_c$. The denoising generator is a binary classifier $y_{j,c}=G(i_j,i_c)$ where $y_{j,c}=1$ if $i_j$ is related to $i_c$ and if irrelevant, $y_{j,c}=0$. As this discrete output is not differentiable, a Gumbel Softmax \cite{Jang2016} is integrated into the denoising generator. Therefore:
\begin{equation}
    p= f(x_j\oplus x_c)
\end{equation}

\begin{equation}
    G(i_j,i_c)=\frac{exp((log(p)+g_1)/\tau)}{\sum_{y=0}^{1}exp(log(p^y(1-p)^{1-y})+g_y)/\tau)}
\end{equation}
where $x_j$ and $x_c$ are the one-hot vector representations of item $i_j$ and $i_c$ respectively, while $\oplus$ is the vector concatenation operation and $f(.)$, here, is an MLP network with a sigmoid activation, performing nonlinear transfer to identify the relevance between the two item. $g_y$ is i.i.d sampled from a Gumbel distribution as a noisy disturber: $g=-log(-log(x))$ and x$\sim$Uniform(0,1). In Eq. 2, $\tau>0$ is the temperature parameter to smooth the discrete distribution of $G$. That is $\tau$ adjusts the sharpness of the relevance estimation generated by $G$. When $\tau\rightarrow0$, $G$ approximates to a one-hot vector. On the other hand, when $\tau\rightarrow\infty$, $G$ cannot distinguish the relevance from the counterpart. Therefore, by applying the simple threshold G$(i_j,i_c)\geq0.5$ item $i_j$ can be classified into positive sub-basket $b^{pos}_t$ and negative sub-basket $b^{neg}_g$ otherwise. Hence, explicitly decomposing the purchase history of user $u$ into a sequence of positive sub-baskets $B^{pos}_{i_c}=\{b^{pos}_1,b^{pos}_2,...,b^{pos}_n\}$ and a sequence of negative sub-baskets $B^{neg}_{i_c}=\{b^{neg}_1,b^{neg}_2,...,b^{neg}_n\}$.

We exploit three kinds of Graph Attention Operations : Vanilla Attention Operation, Graph Convolutional Operation and Graph Attention Operation.

\textbf{Vanilla Attention Operation.} This operation uses the vanilla attention mechanism \cite{He2018}. Given a node $i$ and its neighbors $N_i$, its new embedding $h'_i$ is calculated as follows:
\begin{equation}
\begin{split}
\begin{aligned}
    e_{ij}=\textbf{c}^Ttanh(\textbf{Wh}_j+\textbf{b})\\
    \alpha_{ij}=\frac{exp(e_{ij})}{\sum_{k\in N_i}^{}exp(e_{ij})}\\
    \textbf{h}'_i=\sum_{k\in N_i}^{}\alpha_{ij}\textbf{h}_j
\end{aligned}
\end{split}
\end{equation}
where the context vector $\textbf{c} \in \mathbb{R}^{F'}$, the weight matrix $\textbf{W}\in \mathbb{R}^{F'\times F}$ and the bias vector $\textbf{b}\in \mathbb{R}^{F'}$ are parameters. These parameters are used to calculate the attention score $\alpha_{ij}$, which measures the importance of a neighborhood node $j$ to the node $i$.

\textbf{Graph Convolution Operation.} The Graph Convolutional Operation uses the graph convolutional operation proposed in GCN \cite{Kipf2016}.

\textbf{Graph Attention Operation.} The Graph Attention Operation exploits the multi-head graph attention operation used in Graph Attention Network \cite{Velickovic2017}.

The goal of model optimization is to improve how accurately the denoising generator learns relevance and predicts user preferences for the target item. We aim to ensure that the feature $\textbf{h}^{pos}_{i_c}$ which captures user preference precisely reflect informative semantics towards the target item $i_c$. To achieve this, there are two main viewpoints: \textbf{(1)} relevant items identified by the denoising generator $G$ should strongly indicate the user's preference for the target item $i_c$ compared to others, helping in accurate preference estimation using the positive sub-basket $\textbf{h}^{pos}_{i_c}$. \textbf{(2)} irrelevant items identified by $G$ shouldn't contribute to estimating the user's preference for the target item $i_c$, resulting in a lower preference estimation utilizing $\textbf{h}^{neg}_{i_c}$. Accordingly, we begin by calculating the likelihood of the user purchasing item $i_c$:
\begin{equation}
    D(\textbf{h}^{pos}_{i_c})=\frac{exp(\textbf{h}^{pos}_{i_c}.\textbf{w}_c)}{\sum_{i_l\in I}exp(\textbf{h}^{pos}_{i_c}.\textbf{w}_l)}^{}
\end{equation}
where $\textbf{w}_c$ and $\textbf{w}_l$ are the learnable preference embeddings for item $\textbf{i}_c$ and $\textbf{i}_l$ respectively, $D(\textbf{h}^{pos}_{i_c})\in (0,1)$ is the likelihood where a larger value indicates the higher preference. Then the objective
function is formulated as follows:
\begin{equation}
    L=\sum_{i_c\in b{^{n+1}_u}}\left[ log(D(\textbf{h}^{pos}_{i_c})) + log (1-D(\textbf{h}^{neg}_{i_c}))\right] - \lambda \| \phi \|^2
\end{equation}
where $\lambda$ is the regularization coefficient, $\phi$ represents all model parameters including $\phi_G$ for denoising generator $G$, $\phi_{TG}$ for $TG$ model, and $\phi_D$ for likelihood calculator $D$.

We adopt the two-stage anchor-guided contrastive learning introduced by \cite{Qin2021} to facilitate the optimization of TG-CLEA. Concisely, by turning off $G$ all items in each basket in $\textbf{h}^{pos}_{i_c}$ would be treated as relevant meaning that the original sequence of historical baskets is equivalent to the corresponding positive sub-basket sequence. Hence, we can consider the resultant $\textbf{h}^{pos}_{i_c}$ derived by the TG component as a \textit{preference anchor} $\textbf{h}^{anchor}_{i_c}$. Since $\textbf{h}^{anchor}_{i_c}$ could introduce some uncertainty, it would lead to a relatively low preference estimation, \textit{i.e.,} $D(\textbf{h}^{pos}_{i_c})>D(\textbf{h}^{anchor}_{i_c})$ when denoising generator $G$ performs under expectation. Similarly, $D(\textbf{h}^{anchor}_{i_c})>D(\textbf{h}^{neg}_{i_c})$ when $G$ performs well. Because the negative sub-basket generated by $G$ cannot infer the user’s preference over item $i_c$.

 \begin{table*}
  \caption{Results of TG-CLEA compared against the baselines}
  \label{tab:main_results}
  \vspace{-2mm}
  \resizebox{\textwidth}{!}{
  \begin{tabular}{llccccccccc}
    \toprule
    Dataset &\ Metric &ItemKNN &FPMC &DREAM &Beacon &DNNTSP &TIFU-KNN &ReCANet&CLEA & \textbf{TG-CLEA}\\
    \midrule

    \texttt{Instacart} & \multicolumn{1}{p{2cm}}{\centering Recall@5 \\ Prec@5 \\F1@5 \\NDCG@5}
    &\multicolumn{1}{p{1cm}}{\centering 18.35 \\ 27.09 \\19.19 \\29.50} &\multicolumn{1}{p{1cm}}{\centering 24.80 \\ 39.69 \\27.19 \\45.82}
    &\multicolumn{1}{p{1cm}}{\centering 26.78 \\ 41.30 \\28.68 \\49.05}
    &\multicolumn{1}{p{1cm}}{\centering 31.63 \\ 49.21 \\34.20 \\56.58}
    &\multicolumn{1}{p{1cm}}{\centering 33.45 \\ 51.61 \\36.28 \\59.78}
    &\multicolumn{1}{p{1cm}}{\centering 35.14 \\ 54.48 \\37.54 \\62.11}
    &\multicolumn{1}{p{1cm}}{\centering 35.58 \\ 53.84 \\36.97 \\61.43}
    &\multicolumn{1}{p{1cm}}{\centering 36.47 \\ 55.36 \\39.08 \\63.07}
    &\multicolumn{1}{p{1cm}}{\centering \textbf{39.15} \\ \textbf{60.11} \\ \textbf{42.51} \\ \textbf{69.02}}\\

    \midrule

    \texttt{Dunnhumby} & \multicolumn{1}{p{2cm}}{\centering Recall@5 \\ Prec@5 \\F1@5 \\NDCG@5}
    &\multicolumn{1}{p{1cm}}{\centering 8.08 \\ 27.86 \\11.44 \\23.11} &\multicolumn{1}{p{1cm}}{\centering 10.21 \\ 41.38 \\15.19 \\44.07}
    &\multicolumn{1}{p{1cm}}{\centering 11.14 \\ 42.41 \\16.22 \\47.41}
    &\multicolumn{1}{p{1cm}}{\centering 12.68 \\ 49.57 \\18.31 \\54.29}
    &\multicolumn{1}{p{1cm}}{\centering 14.11 \\ 52.09 \\20.13 \\57.63}
    &\multicolumn{1}{p{1cm}}{\centering 14.49 \\ 57.62 \\21.44 \\61.29}
    &\multicolumn{1}{p{1cm}}{\centering 15.10 \\ 58.26 \\21.83 \\62.15}
    &\multicolumn{1}{p{1cm}}{\centering 15.34 \\ 59.03 \\22.49 \\63.08}
    &\multicolumn{1}{p{1cm}}{\centering \textbf{17.19} \\ \textbf{62.36} \\ \textbf{24.09} \\ \textbf{67.43}}\\

    \midrule

    \texttt{Ta-Feng} & \multicolumn{1}{p{2cm}}{\centering Recall@5 \\ Prec@5 \\F1@5 \\NDCG@5}
    &\multicolumn{1}{p{1cm}}{\centering 13.33 \\ 12.17 \\10.52 \\15.45}
    &\multicolumn{1}{p{1cm}}{\centering 15.91 \\ 13.67 \\11.88 \\20.40}
    &\multicolumn{1}{p{1cm}}{\centering 16.93 \\ 14.04 \\12.46 \\21.28}
    &\multicolumn{1}{p{1cm}}{\centering 18.21 \\ 15.76 \\13.74 \\23.83}
    &\multicolumn{1}{p{1cm}}{\centering 18.58 \\ 16.88 \\14.92 \\24.84}
    &\multicolumn{1}{p{1cm}}{\centering 19.23 \\ 17.75 \\15.22 \\25.68}
    &\multicolumn{1}{p{1cm}}{\centering 19.70 \\ 17.03 \\14.96 \\26.81}
    &\multicolumn{1}{p{1cm}}{\centering 20.03 \\ 18.16 \\15.56 \\27.17}
    &\multicolumn{1}{p{1cm}}{\centering \textbf{23.12} \\ \textbf{22.53} \\ \textbf{18.29} \\ \textbf{31.14}}\\
    \bottomrule
  \end{tabular}
  }
  \vspace{-2mm}
\end{table*}

\section{Experiment}
We conduct extensive experiments to evaluate the performance of TG-CLEA via answering the following research questions:
\begin{itemize}
\item \textbf{RQ1:} Can TG-CLEA outperform the state-of-the-art methods on the next basket recommendation accuracy?
\item \textbf{RQ2:} Whether the anchor-guided contrastive learning of the TG-CLEA method benefits the performance?
\item \textbf{RQ3:} How much the denoising generator $G$ affect the performance?
\end{itemize}

\subsection{Experimental Setup}
\begin{itemize}
\item \textbf{Dataset.} We exactly follow \cite{Qin2021} to evaluate TG-CLEA on three real-world datasets including Instacart, Dunnhumby, and Ta-Feng datasets. The detailed statistics are summarized in Table 1. For data splitting, we also follow \cite{Qin2021} to divide the datasets.
\item \textbf{Baselines} To demonstrate the effectiveness of the method, we compare TG-CLEA with eight baselines including ItemKNN \cite{Sarwar2001}, FPMC \cite{Rendle2010}, DREAM \cite{Yu2016}, Beacon \cite{Le2019}, DNNTSP \cite{Yu2020}, TIFU-KNN \cite{Hu2020}, CLEA \cite{Qin2021}, and ReCANet \cite{Ariannezhad2022}.
\item \textbf{Evaluation Metrics} The performance of TG-CLEA is evaluated based on the widely used Precision@$K$ (Prec@$K$), Recall@$K$, F1@$K$, and NDCG@$K$ as evaluation metrics where $K$ is set to 5 and 10 in our experiments. The statistical significance test is conducted by performing the paired \textit{t-test}.

\item \textbf{Parameter Settings} In our experiments, Adam \cite{Kingma2014} is used as the optimizer, with a batch size of 32 for mini-batch. A learning rate of $1\mathrm{e}^{-3}$ was used to pre-train and set to $1\mathrm{e}^{-4}$ for subsequent optimization of the TG-CLEA. In all datasets, the embedding size is set to 128.
\end{itemize}

\subsection{Result Analysis}
Table 2 summarizes experimental results obtained by different methods. Our observations are as follows (RQ1):
\begin{itemize}
\item \textbf{Utilizing a denoising generator followed by contrastive learning benefits the NBR.} The proposed framework TG-CLEA and its variant CLEA achieve significant improvements over other methods. The superiority of TG-CLEA and CLEA demonstrate the benefits of the denoising generator and relevance modeling in NBR task.
\item  \textbf{Graph attention mechanisms are beneficial.} The utilization of graph attention mechanisms that can capture intricate relationships and patterns, contributes to further performance improvements. When we compare CLEA (that relies on GRU to model the sequential dependency) and TG-CLEA (that incorporates graph attention mechanisms with prior denoised data), TG-CLEA outperforms CLEA.
\end{itemize}

\begin{figure}[h]
  \centering
  \includegraphics[width=\linewidth]{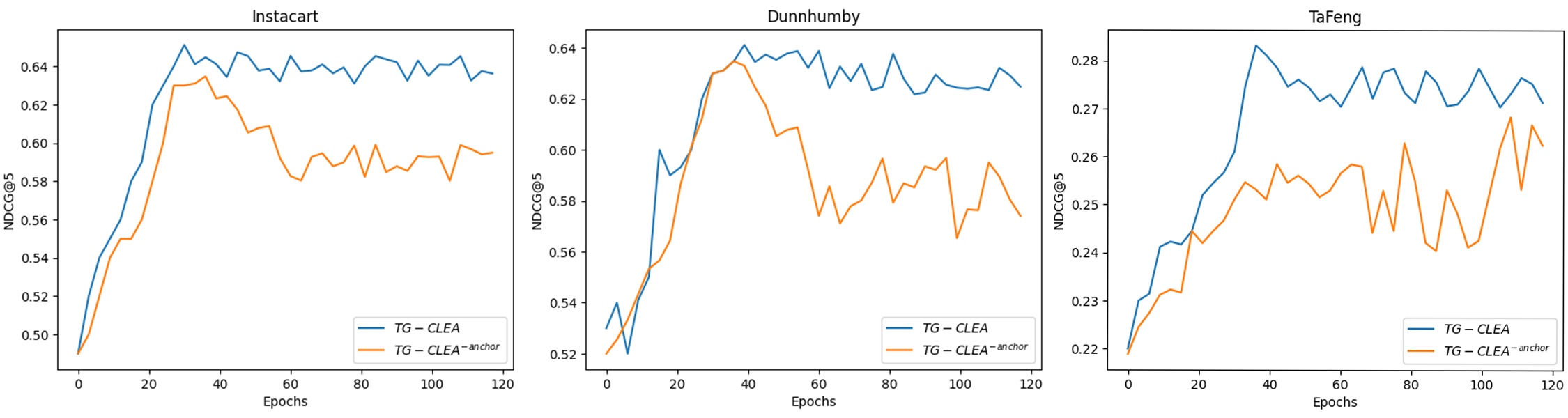}
  \caption{Performance curves of TG-CLEA and TG-CLEA$^{-anchor}$ with varying iteration numbers.}
\end{figure}

\subsection{Ablation Study}
We utilize the original basket sequence as an anchor
to guide both relevance and preference learning. Hence, we investigate the effect of this contrastive learning process by removing this anchor-guided objective that we call TG-CLEA$^{-anchor}$. Figure 2 plots the performance curves of TG-CLEA and TG-CLEA$^{-anchor}$. We can see that compared with TG-CLEA$^{-anchor}$, TG-CLEA obtains a better performance and converges faster. These observations on all three datasets are quite consistent. It demonstrates the correctness of the anchor-guided contrastive learning in TG-CLEA (RQ2).

Moreover, we remove the denoising generator $G$. Therefore, the original basket sequence $B_u$ is not divided into two sub-baskets to obtain its aggregated representation $h^{anchor}$. We name this degraded model as $TG-CLEA^{-den}$, and perform optimization. We also choose not to split the original basket into two disjoint sub-baskets. That is, we only depend on the output of $G(i_j,i_c)$ as an attention mechanism to derive the sub-basket representations. We name this variant as $TG-CLEA^{soft}$ and perform optimization once again. The results are shown in Table 3 (RQ3).

 \begin{table}
  \caption{Performance comparison of TG-CLEA variation models}
  \label{tab:ablation_results}
  \vspace{-2mm}
  \resizebox{\columnwidth}{!}{
  \begin{tabular}{ccccc}
    \toprule
    Dataset &\ Evaluation Metric &TG-CLEA &$\text{TG-CLEA}^{\text{-den}}$ &$\text{TG-CLEA}^{\text{soft}}$\\
    \midrule

    \texttt{Instacart} & \multicolumn{1}{p{2cm}}{\centering Recall@5 \\ Prec@5 \\F1@5 \\NDCG@5}
    &\multicolumn{1}{p{1cm}}{\centering 37.40 \\57.37 \\40.28 \\65.48}
    &\multicolumn{1}{p{1cm}}{\centering 33.22 \\ 50.43 \\34.77 \\58.07}
    &\multicolumn{1}{p{1cm}}{\centering 34.93 \\ 55.61 \\38.15 \\62.24}\\

    \texttt{Dunnhumby} & \multicolumn{1}{p{2cm}}{\centering Recall@5 \\ Prec@5 \\F1@5 \\NDCG@5}
    &\multicolumn{1}{p{1cm}}{\centering 15.76 \\ 60.14 \\22.91 \\64.12}
    &\multicolumn{1}{p{1cm}}{\centering 12.45 \\ 49.16 \\18.14 \\55.42}
    &\multicolumn{1}{p{1cm}}{\centering 13.73 \\ 56.38 \\20.73 \\60.51}\\

    \texttt{Ta-Feng} & \multicolumn{1}{p{2cm}}{\centering Recall@5 \\ Prec@5 \\F1@5 \\NDCG@5}
    &\multicolumn{1}{p{1cm}}{\centering 21.33 \\ 19.77 \\16.09 \\28.32}
    &\multicolumn{1}{p{1cm}}{\centering 18.44 \\ 16.67 \\14.39 \\24.84}
    &\multicolumn{1}{p{1cm}}{\centering 19.81 \\ 17.51 \\15.19 \\25.39}\\
    \bottomrule
  \end{tabular}
  }
  \vspace{-2mm}
\end{table}

\section{Conclusions}
The next basket recommendation task predicts user purchases based on past behavior, but irrelevant items lower its accuracy. We proposed the TG-CLEA method that integrates graph attention mechanisms to distinguish relevant from irrelevant items, creating sub-basket sequences and representing user preferences with graph structures. By dynamically exploring user preferences and employing contrastive loss, TG-CLEA significantly improves next basket recommender system performance.

\bibliographystyle{unsrt}
\bibliography{main}

\end{document}